\documentclass[copyright,creativecommons]{eptcs}
\providecommand{\event}{ACL2 2026} 
\usepackage{underscore}           

\usepackage{graphicx}
\usepackage{xcolor} 
\usepackage{amsmath}
\usepackage{amsthm}
\usepackage{amsfonts}
\usepackage{amssymb}

\usepackage{xurl}

\usepackage{listings}
\definecolor{commentsColor}{rgb}{0.497495, 0.497587, 0.497464}
\definecolor{keywordsColor}{rgb}{0.000000, 0.000000, 0.635294} 
\definecolor{stringColor}{rgb}{0.558215, 0.000000, 0.135316}
\title{An Alternative Proof in ACL2(r) of Euler's Solution to the Basel Problem}
\author{Ruben Gamboa
\institute{University of Wyoming  \\ Laramie, Wyoming \\ \& Kestrel Institute \\ Palo Alto, California}
\email{ruben@uwyo.edu}
}
\def\titlerunning{Basel Problem}
\def\authorrunning{Gamboa}

\begin{document}
\maketitle

\begin{abstract}
Leonhard Euler showed in 1735 that the sum of the squares of the reciprocals of 
the positive integers is exactly $\frac{\pi^2}{6}$. The problem was originally posed in 
1650, but it eluded even the greatest mathematical minds of the time, including 
the Bernoullis, Leibniz, Stirling, and de Moivre. When a young Euler solved this 
problem, his reputation as a top mathematician was ensured. In this paper, we 
present a proof in ACL2(r) of this remarkable result. Rather than formalizing 
Euler's original proof, we use a more modern argument that is more suitable to 
the logic of ACL2(r). This proof is an entirely algebraic version of the 
``Lighthouse Proof'' which uses a geometric argument to motivate the 
appearance of $\pi$ in the final formula.
\end{abstract}

\section{Introduction}
\label{sec:intro}

The harmonic series $\sum_{i=1}^{\infty} \frac{1}{i}$ is well known to be
divergent, but what if the terms are squared? That is, does 
$\sum_{i=1}^{\infty} \frac{1}{i^2}$ converge, and if so, what does it converge
to?
 
The convergence of this series is not difficult to establish. The series has
only positive terms, so it is increasing. Moreover, it is not too difficult
to find an upper bound for it. In Sec.~\ref{sec:series}, we show that 2 is
a suitable upper bound. Those two facts are enough to guarantee convergence.

But the actual limit is much more difficult to find. Euler was the first
mathematician to find this limit, and he did so in 1734, nearly 100 years
after the problem was posed. At the time, Euler was living in the city of 
Basel, Switzerland, 
as did the Bernoullis, who had tried and failed to find this limit. Hence, the
problem of finding this limit became known as the ``Basel Problem.''

What Euler found is that the sum converges to
$\frac{\pi^2}{6}$, which is remarkable since the sum itself is a simple
recursive function entirely in the language of ACL2, but the right-hand side introduces
the irrational number $\pi$, which (being irrational) is entirely outside  
the language of ACL2. Hence, ACL2(r) is required even to state the theorem.

The ACL2(r) variant of ACL2 introduces the irrational numbers into ACL2.
It is based on non-standard analysis, which provides a rigorous framework 
for reasoning about notions such as ``nearly zero,'' ``infinitely large,'' and 
``almost equal'' (\texttt{i-small}, \texttt{i-large}, and \texttt{i-close} in 
ACL2(r)). Sec.~\ref{sec:preliminaries} provides a brief overview of the 
concepts from non-standard analysis that are relevant to this paper.
Note that in the sequel we will use the terms ACL2 and ACL2(r) interchangeably, 
but that this entire formalization must be carried out in ACL2(r).

In this paper we formalize in ACL2 a modern proof of 
$\sum_{i=1}^{\infty} \frac{1}{i^2} = \frac{\pi^2}{6}$
that is based not on Euler's original approach but on more geometric 
ideas~\cite{3b1b:basel}.
We note that this limit is Problem \#14 in Freek Wiedijk's list 
``Formalizing 100 Theorems''~\cite{freek:100-thms}.

Sec.~\ref{sec:series} establishes some important results about the series itself,
including its upper bound and the important result that the partial sums are
close to each other for large values of $n$. It is worth noting that the upper
bound follows by considering the integral version of the sum and using induction,
which is well-suited for ACL2. Perhaps surprisingly, the results in this section 
are key lemmas needed in the proof of Stirling's approximation to the factorial 
function, which is presented in a companion paper~\cite{Gam:stirling}.

Sec.~\ref{sec:key-lemma} introduces the key lemma in the proof. The lemma states
that a particular sum involving powers of the complex roots of unity is equal to
$2^{2n-3}$. Although it is not immediately obvious why this sum is related to the
Basel series, it is a crucial step in the proof.

Sec.~\ref{sec:subtleties} shows how the key lemma is used to establish the sum 
of a real-valued series that is closely related to the Basel series. This series adds the
squares of the reciprocals of the odd integers, so it appears to be roughly half 
of the original series. In fact, it is not exactly half, but 3/4 of the original
series, as shown in Sec.~\ref{sec:putting-together}. That section also shows
how to combine all the pieces developed thus far to show that the limit of the Basel series is
exactly $\frac{\pi^2}{6}$.

\section{Preliminaries}
\label{sec:preliminaries}

Non-standard analysis is a rigorous framework for reasoning about analysis,
using the intuitive notions of ``infinitely small'' and ``infinitely large'' 
numbers that Newton and Leibniz used in their original development of calculus.
This formalization of analysis is better suited to ACL2 than Cauchy and Weierstrass's
$\epsilon$-$\delta$ approach, because it replaces quantifier reasoning
(e.g., $\forall\epsilon>0, \exists\delta>0$ such that \dots), with simpler
arguments that rely only on algebra and induction. There are a number of
excellent introductions to non-standard analysis, including~\cite{Robinson:nsa,Robert:nsa}.
This brief section provides a high-level overview of the concepts that are
most relevant to this paper.
 
The non-standard real line looks just like the normal real line, but
some real numbers are called ``standard.'' All the real numbers we've ever
encountered in ``normal'' mathematics, e.g., $0$, $1$, $\pi$, $e$, etc., are 
standard. But there are also non-standard numbers, some of which are larger than
all the standard positive numbers, and some of which are positive, yet smaller 
than all the standard positive numbers. These small numbers are sometimes called 
``infinitesimals'' and are suggestive of the $\epsilon$ in the 
$\epsilon$-$\delta$ definition of limits. All numbers that are limited, that is
bounded by some standard number, can be written as $x = {}^*x + \epsilon$, where 
${}^*x$ is a standard number called the (unique) standard part of $x$, and $\epsilon$ is 
an infinitesimal. The standard part of a standard number is the number itself,
and the standard part function obeys nice algebraic properties, such as 
${}^*(x+y) = {}^*x + {}^*y$ and $x \le y \Rightarrow {}^*x \le {}^*y$.
However, ${}^*(x\cdot y) = {}^*x \cdot {}^*y$ only holds if $x$ and $y$ are 
limited.

A sequence $a_1, a_2, a_3, \dots$ of real numbers converges to a limit $L$ 
if ${}^*a_n = L$ for all infinitely large $n$. Equivalently, the sequence
converges if $a_i$ is limited and $a_i\approx a_j$ for all 
infinitely large $i$ and $j$. 
Once the basic concept of limit is established, the rest of calculus follows.
I.e., the property of continuity, derivatives, and integrals are all defined
in terms of limits, just as in the $\epsilon$-$\delta$ approach.

\section{Exploring the Series}
\label{sec:series}

We begin by defining the function $\sum_{i=0}^{n}{\frac{1}{i^2}}$ in ACL2. Traditionally, recursive definitions
over the natural numbers start at $n$ and work down to $0$. However, we chose
to follow the more traditional mathematical direction of starting at $1$ and
ending at $n$, because that lines up better with the mathematical presentation
of the problem.
\begin{lstlisting}
(defun basel-series (i n)
  (declare (xargs :measure (nfix (- n i))))
  (if (zp (- n i))
      0
      (+ (expt i -2)
         (basel-series (1+ i) n))))
\end{lstlisting}
Aside: note that the function computes the Basel series from $i$ to $n-1$,
where $1 \le i < n$. This
does not change anything, but it keeps the notation simpler when equating sums
to integrals as we'll do next.

In order to estimate the value of this series, we will use the corresponding
integral, which is much easier to compute. Calculating integrals in ACL2 is
tedious, but using the facts that $\frac{1}{x^2}$ and $-\frac{1}{x}$ are continuous for positive $x$
and the fundamental theorem of calculus, we can introduce the integral from $a$ to $b$ 
of $\frac{1}{x^2}$ in ACL2 as
$$\text{\texttt{(int-expt-2 a b)}} \triangleq \int_{a}^{b}\frac{1}{x^2}\,dx = \frac{1}{a} - \frac{1}{b}.$$

We proceed by breaking down the integral into unit integrals with limits of $i$ and $i+1$ where 
$i$ is an integer. Since $\frac{1}{x^2}$ is a decreasing function for positive $x$, 
we can prove in ACL2 that for $i\ge1$,
$$\frac{1}{(i+1)^2} \le \int_{i}^{i+1} \frac{1}{x^2}\,dx \le \frac{1}{i^2}.$$
Consequently, for $i\ge2$,
$$\int_{i}^{i+1} \frac{1}{x^2}\,dx \le \frac{1}{i^2} \le \int_{i-1}^{i} \frac{1}{x^2}\,dx .$$
And adding up these terms gives
$$\sum_{i=2}^{n-1} \int_{i}^{i+1} \frac{1}{x^2}\,dx \le \sum_{i=2}^{n-1} \frac{1}{i^2} \le \sum_{i=2}^{n-1} \int_{i-1}^{i} \frac{1}{x^2}\,dx .$$
The summation of the integrals can be defined in ACL2 easily. Then, using induction,
it is straightforward to show that for $i\ge1$,
$$\text{\texttt{(sum-int-expt-2 i n)}} \triangleq \sum_{k=i}^{n-1} \int_{k}^{k+1} \frac{1}{x^2}\,dx
= \int_{i}^{n} \frac{1}{x^2}\,dx \triangleq \text{\texttt{(int-expt-2 i n)}}.$$
It follows that
$$\int_{2}^{n} \frac{1}{x^2}\,dx \le \sum_{i=2}^{n-1}\frac{1}{i^2} \le \int_{1}^{n-1} \frac{1}{x^2}\,dx .$$
Evaluating the last integral gives
$$\sum_{i=1}^{n-1}\frac{1}{i^2} = 1+\sum_{i=2}^{n-1}\frac{1}{i^2} \le 1+\int_{1}^{n-1} \frac{1}{x^2}\,dx = 1+1-\frac{1}{n-1} \le 2.$$
And this is summarized in the following ACL2 theorem, which provides a gross bound
on the value of the Basel series:
\begin{lstlisting}
(defthmd basel-series-gross-bounds
    (implies (and (posp i)
                  (posp n)
                  (<= i n))
             (and (<= 0 (basel-series i n))
                  (<= (basel-series i n) 2)))
  :hints ...)
\end{lstlisting}

An important consequence of this result is that the series is limited in the
sense of non-standard analysis. That's one of two criteria for a series to
be convergent, so we now turn our attention to the second criterion, namely
that when $m$ and $n$ are large integers, the series result in close values.
That is,
$$\sum_{i=1}^{m}\frac{1}{i^2} \approx \sum_{i=1}^{n}\frac{1}{i^2}.$$
We emphasize here that the words ``small,'' ``large,'' ``limited,'' and ``close'' are all 
used in the precise, technical sense of non-standard analysis.

To prove this result, we start by splitting the series into two parts. For
ease of presentation, suppose that $m\le n$. Then we can write
$$\sum_{i=1}^{n}\frac{1}{i^2} = \sum_{i=1}^{m}\frac{1}{i^2} + \sum_{i=m+1}^{n}\frac{1}{i^2}.$$
As before, we use the integral equivalent to get a bound on the last series:
$$\sum_{i=m+1}^{n}\frac{1}{i^2} \le \int_{m}^{n} \frac{1}{x^2}\,dx = \frac{1}{m} - \frac{1}{n}.$$
At this point, we simply observe that since $m$ and $n$ are large, $\frac{1}{m}$ and $\frac{1}{n}$
are small, so $\frac{1}{m} - \frac{1}{n}$ is small. Therefore, $\sum_{i=m+1}^{n}\frac{1}{i^2}$ is 
also small. This establishes the second main result of this section:
\begin{lstlisting}
(defthmd basel-series-close-for-large-values
     (implies (and (posp m)
                   (posp n)
                   (posp i)
                   (<= i m)
                   (<= i n)
                   (i-large m)
                   (i-large n))
              (i-close (basel-series i m)
                       (basel-series i n)))
  :hints ...)
\end{lstlisting}
Thus, both criteria for convergence are satisfied, and we can now conclude that
the Basel series converges to some limit that is at most $2$. We will show in the  
remainder of this paper that this limit is exactly $\frac{\pi^2}{6}$.

\section{The Key Lemma}
\label{sec:key-lemma}

\begin{figure}
\centering
\includegraphics[scale=0.4]{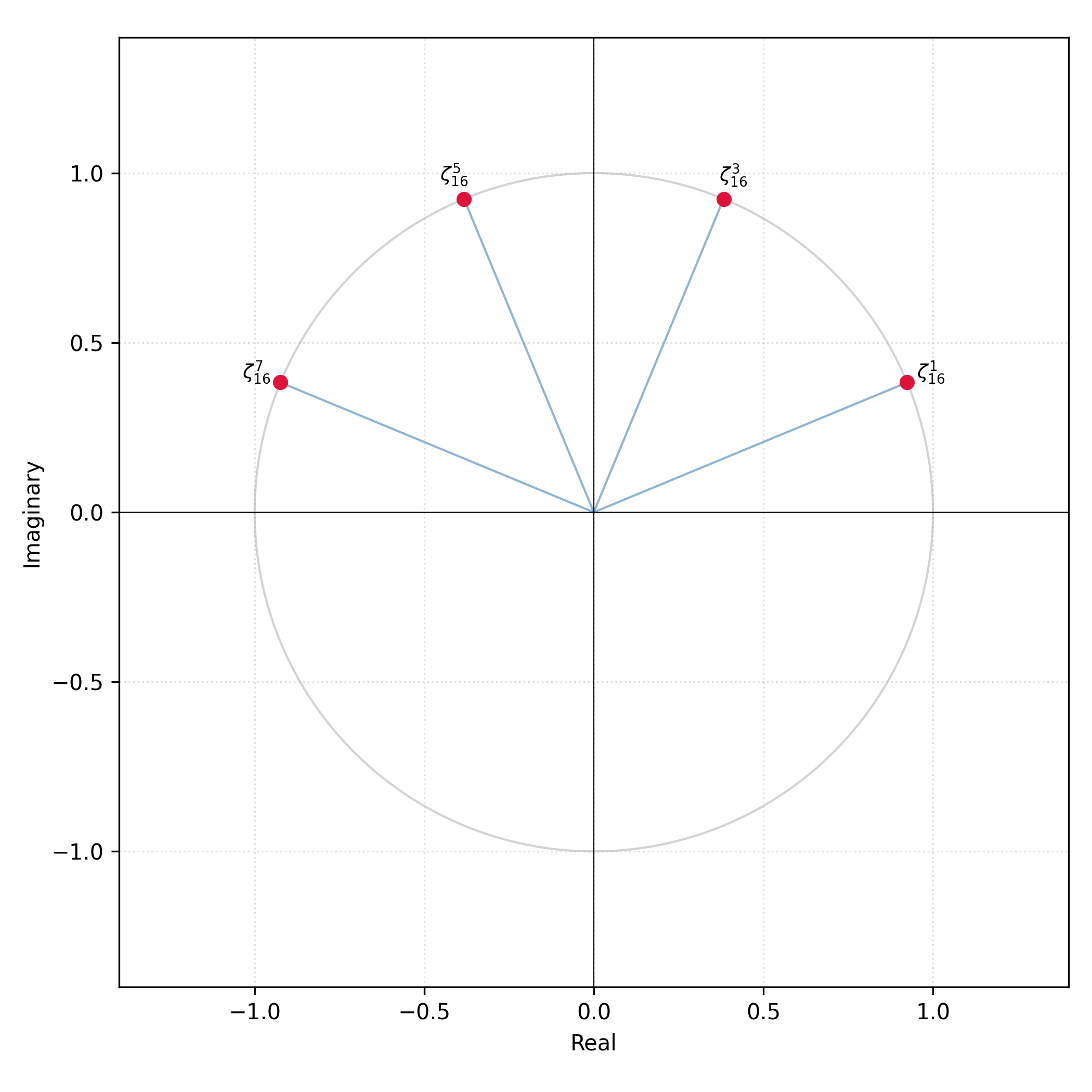}
\caption{Relevant powers of the roots of unity for $n=3$.}
\label{fig:lighthouse}
\end{figure}

The ``Lighthouse Proof'', which we follow in this paper, uses
properties of the powers of the complex roots of unity. Let
$\zeta_m$ be the $m^\text{th}$ complex root of unity, and
$\zeta_m^k$ be the $k^\text{th}$ power of $\zeta_m$; i.e., $\zeta_m^k = (e^{2\pi i/m})^k$. For a
fixed value of $n$, we will consider the following sum:
\begin{equation}
  \label{eq:sum-roots}
  \omega_n \triangleq \sum_{k=1}^{2^{n-1}} \frac{1}{\left|1-\zeta_{2^{n+1}}^{2k-1}\right|^2}
\end{equation}
This summation is a function of $n$, and it adds some but not all
the powers of unity. For a fixed value of $n$, $\omega_n$ adds up powers
of $\zeta_{2^{n+1}}$, but only the odd powers with positive imaginary
parts. As Fig.~\ref{fig:lighthouse} shows, the relevant roots of unity 
for $n=3$ are $\zeta_{16}^1$, $\zeta_{16}^3$, $\zeta_{16}^5$, and $\zeta_{16}^7$. 

We define $\omega_n$ in ACL2 in steps. First, we define the 
function \texttt{(zeta n)} as the $n^\text{th}$ complex root 
of unity:
\begin{lstlisting}
(defun zeta (n)
  (acl2-exp (* 2 (acl2-pi) #c(0 1) (/ n))))
\end{lstlisting}
Then we define the term inside the summation in Eq.~\ref{eq:sum-roots} as 
\texttt{(omega-term k n)}:
\begin{lstlisting}
(defun omega-term (k n)
  (/ (expt (norm-2c (- 1 (expt (zeta (expt 2 (1+ n)))
                               (- (* 2 k) 1))))
           2)))
\end{lstlisting}
It is worth noting that these definitions use both \texttt{acl2-exp} and
\texttt{expt}. The former returns the exponential function of a real or complex
number, while the latter returns the integer power of a number. We need both
to capture the integer powers of the complex roots of unity.

Finally, we define the function
$$\text{\texttt{(omega-series k0 m n)}} \triangleq \sum_{k=k_0}^{m} \frac{1}{\left|1-\zeta_{2^{n+1}}^{2k-1}\right|^2}.$$

\begin{figure}
\centering
\includegraphics[scale=0.5]{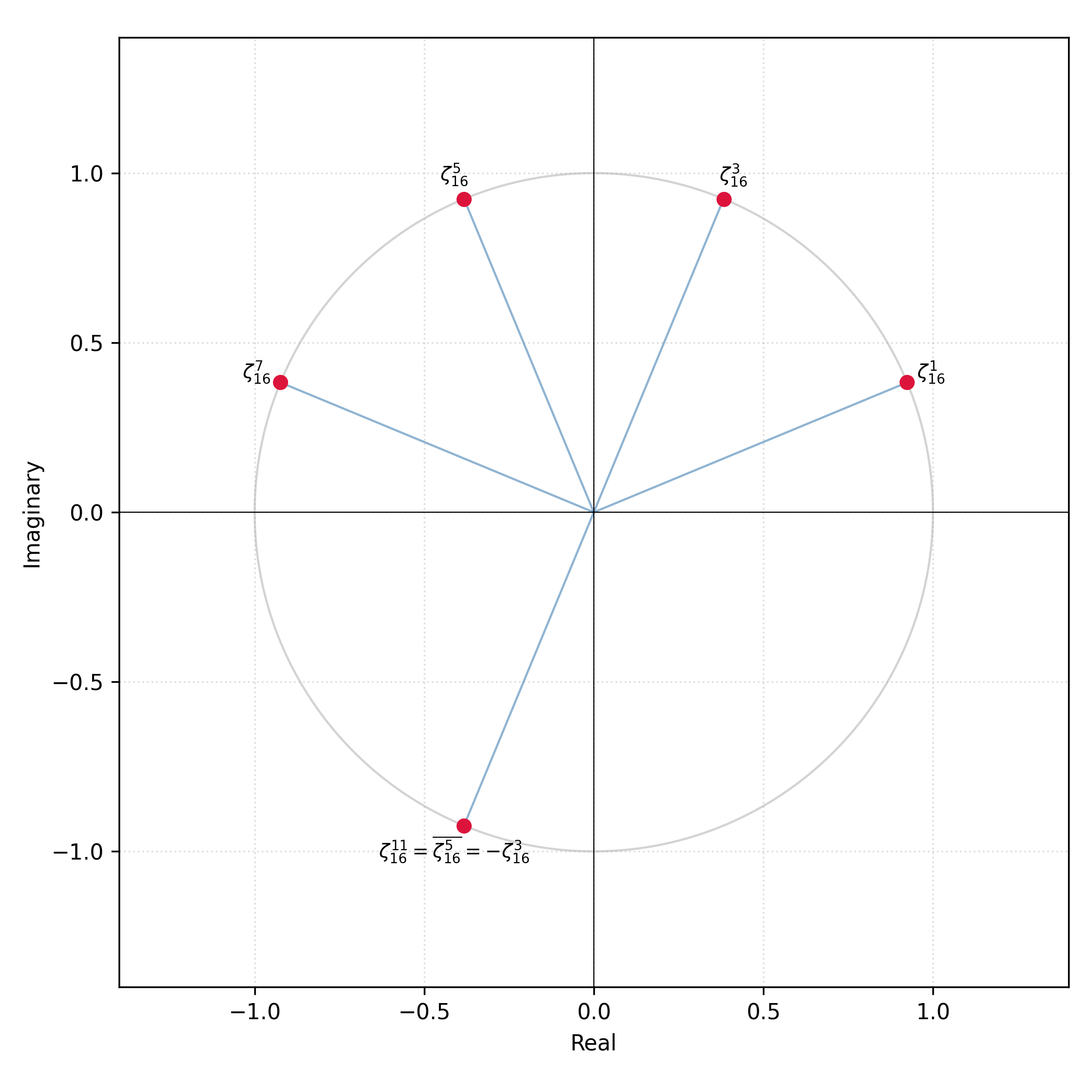}
\caption{Conjugate roots of unity for $n=3$.}
\label{fig:conjugate}
\end{figure}

The key lemma of the Lighthouse Proof is that $\omega_n$ is equal to $2^{2n-3}$ 
for all $n\ge1$. We prove this in ACL2 by induction on $n$. The base case, when
$n=1$, is 
straightforward, since both sides of the equation are equal to $1/2$. For the
induction step, we need the more complicated lemma that $\omega_{n+1} = 4\omega_n$.
To do so, we first extend the sum in $\omega_n$ to include all the odd powers of 
$\zeta_{2^{n+1}}$. As Fig.~\ref{fig:conjugate} suggests, the points in the lower
quadrants are very much related to the ones in upper quadrants. For $n=3$, we
get that $\zeta_{16}^{11} = -\zeta_{16}^3$. Indeed, for arbitrary $n$,
we have that $\zeta_{2^{n+1}}^{2^n} = \left(e^{2\pi i/2^{n+1}}\right)^{2^n} = e^{i \pi} = -1$.
(The last part of that equation, first established by the same Euler who solved the
Basel problem, was proved in ACL2 in~\cite{Gam:dissertation}.) In this case,
we have that $\zeta_{16}^{11} = \zeta_{16}^{8} \times \zeta_{16}^{3} = -\zeta_{16}^3$.
The following ACL2 lemma establishes this more generally:
\begin{lstlisting}
(defthmd paired-omega-terms
    (implies (and (posp n)
                  (posp j)
                  (<= j (expt 2 (1- n))))
             (equal (omega-term (+ (expt 2 (1- n)) j) n)
                    (omega-term (- (expt 2 (1- n)) (- j 1)) n)))
  :hints ...)
\end{lstlisting}
The theorem above immediately implies that the sum of the powers in the upper
quadrants is the same as the sum of the powers in the lower quadrants.
So we can now extend the sum in $\omega_n$ to include all the odd powers of 
$\zeta_{2^{n+1}}$ as follows:
\begin{align*}
\omega_n = 
\sum_{k=1}^{2^{n-1}} \frac{1}{\left|1-\zeta_{2^{n+1}}^{2k-1}\right|^2}
&= \frac{1}{2}\left(\sum_{k=1}^{2^{n-1}} \frac{1}{\left|1-\zeta_{2^{n+1}}^{2k-1}\right|^2} + \sum_{k=2^{n-1}+1}^{2^n} \frac{1}{\left|1-\zeta_{2^{n+1}}^{2k-1}\right|^2} \right) \\
&= \frac{1}{2}\left(\sum_{k=1}^{2^{n-1}} \frac{1}{\left|1-\zeta_{2^{n+1}}^{2k-1}\right|^2} + \sum_{k=1}^{2^{n-1}} \frac{1}{\left|1-\zeta_{2^{n+1}}^{2(2^{n-1}+k)-1}\right|^2} \right) \\
&= \frac{1}{2}\left(\sum_{k=1}^{2^{n-1}} \frac{1}{\left|1-\zeta_{2^{n+1}}^{2k-1}\right|^2} + \sum_{k=1}^{2^{n-1}} \frac{1}{\left|1+\zeta_{2^{n+1}}^{2k-1}\right|^2} \right) \\
&= \frac{1}{2}\sum_{k=1}^{2^{n-1}} \left(\frac{1}{\left|1-\zeta_{2^{n+1}}^{2k-1}\right|^2} + \frac{1}{\left|1+\zeta_{2^{n+1}}^{2k-1}\right|^2} \right)
\end{align*}
It is now time to define \textbf{omega-series-dual} similarly to \textbf{omega-series}.
$$\text{\texttt{(omega-series-dual k0 m n)}} \triangleq \sum_{k=k_0}^{m} \frac{1}{\left|1+\zeta_{2^{n+1}}^{2k-1}\right|^2}.$$
With this function, we can now state the corresponding theorem in ACL2:
\begin{lstlisting}
(defthmd paired-omega-series-half
    (implies (posp n)
             (equal (omega-series 1 (expt 2 (1- n)) n)
                    (* 1/2 
                       (+ (omega-series 1 (expt 2 (1- n)) n)
                          (omega-series-dual 1 (expt 2 (1- n)) n)))))
  :hints ...) 
\end{lstlisting}

To proceed, we need some basic facts about complex numbers. 
Although many facts regarding the functions \texttt{acl2-exp} 
and \texttt{expt} had already been formalized in ACL2, we had to prove a number 
of new theorems about their
interaction, including the following one, which is critical here:
\begin{lstlisting}
(defthm expt-acl2-exp
    (implies (and (integerp n)
                  (<= 0 (imagpart x))
                  (< (imagpart x) (* 2 (acl2-pi)))
                  (acl2-numberp x))
             (equal (expt (acl2-exp x) n)
                    (acl2-exp (* x n))))
  :hints ...)
\end{lstlisting}
Next, note
that $e^{i\theta} = \cos(\theta) + i\sin(\theta)$ is real only when 
$\sin(\theta)=0$, which means $\theta = 0$ or $\theta = \pi$ for 
$\theta\in[0,2\pi)$. This means that for $1\le k \le 2^n$
$$\zeta_{2^{n+1}}^{2k-1} = e^{2\pi i (2k-1) / 2^{n+1}}
\in \left\{e^{2\pi i \times 1 / 2^{n+1}}, 
e^{2\pi i \times 3 / 2^{n+1}}, \dots,
e^{2\pi i \times 5 / 2^{n+1}}, \dots,
e^{2\pi i \times (2^{n+1}-1) / 2^{n+1}}\right\}
$$
Since the coefficients of $i\pi$ in the exponent are all of the form
$j/2^n$ for an \textbf{odd} integer $j$, $\zeta_{2^{n+1}}^{2k-1}$ is 
never real, and in particular neither $1-\zeta_{2^{n+1}}^{2k-1}$ nor 
$1+\zeta_{2^{n+1}}^{2k-1}$ can be zero. This justifies their use in
the denominator, as in this expression introduced above:
\begin{equation}
\omega_n = \frac{1}{2}\sum_{k=1}^{2^{n-1}} \left(\frac{1}{\left|1-\zeta_{2^{n+1}}^{2k-1}\right|^2} + \frac{1}{\left|1+\zeta_{2^{n+1}}^{2k-1}\right|^2} \right)
\label{wn-equation}
\end{equation}
Simple algebra shows that for non-zero $x$ and $y$, $\frac{1}{x} + \frac{1}{y} = \frac{x+y}{xy}$,
so
$$\frac{1}{\left|1-\zeta_{2^{n+1}}^{2k-1}\right|^2} + \frac{1}{\left|1+\zeta_{2^{n+1}}^{2k-1}\right|^2}
= \frac{\left|1-\zeta_{2^{n+1}}^{2k-1}\right|^2 + \left|1+\zeta_{2^{n+1}}^{2k-1}\right|^2}{\left|1-\zeta_{2^{n+1}}^{2k-1}\right|^2 \times \left|1+\zeta_{2^{n+1}}^{2k-1}\right|^2}
$$ 
Since $|z|^2 = z \overline{z}$ for any complex number $z$, the numerator can be
rewritten as $2+2|\zeta_{2^{n+1}}^{2k-1}|^2=4$, where the last equality follows
from the fact that $\zeta_{2^{n+1}}^{2k-1}$ is a root of unity, so its magnitude is $1$.
Similarly, the denominator becomes $\left|1-\left(\zeta_{2^{n+1}}^{2k-1}\right)^2\right|^2$.
The final step is to recognize that for any naturals $u$ and $v$, $\zeta_{2u}^{2v} = \left(e^{2\pi i/2u}\right)^{2v} = \left(e^{2\pi i/u}\right)^{v} = \zeta_u^v$.
Thus, Eq.~\ref{wn-equation} can be rewritten as
\begin{equation}
\omega_n = \frac{1}{2}\sum_{k=1}^{2^{n-1}} \frac{4}{\left|1-\left(\zeta_{2^{n+1}}^{2k-1}\right)^2\right|^2}
= 4 \times \frac{1}{2}\sum_{k=1}^{2^{n-1}} \frac{1}{\left|1-\zeta_{2^n}^{2k-1   }\right|^2}
= 4 \times \sum_{k=1}^{2^{n-2}} \frac{1}{\left|1-\zeta_{2^n}^{2k-1   }\right|^2}
= 4 \omega_{n-1}
\end{equation}
In the last step, we used once again the lemma that the sum of the powers in 
the upper quadrants is the same as the sum of the powers in the lower quadrants,
which earlier allowed us to derive Eq.~\ref{wn-equation}.

Finally, observe that $w_1 = \sum_{k=1}^{2^{1-1}} \frac{1}{\left|1-\zeta_{2^{n+1}}^{2k-1}\right|^2}
= \frac{1}{\left|1-\zeta_{2^{1+1}}^{2(1)-1}\right|^2} 
= \frac{1}{\left|1-\zeta_{4}\right|^2} 
= \frac{1}{\left|1-i\right|^2} 
= \frac{1}{2}
= 2^{2(1)-3}$.
Using the fact that $w_n=4 w_{n-1}$ for $n>1$, a simple induction yields that
$w_n=2^{2n-3}$ for all positive integers $n$. In ACL2, this yields the main
lemma of the Lighthouse proof:
\begin{lstlisting}
(defthmd omega-series-closed-form
  (implies (posp n)
           (equal (omega-series 1 (expt 2 (1- n)) n)
                  (expt 2 (- (* 2 n) 3))))
  :hints ...)
\end{lstlisting}

\section{Navigating the Subtleties}
\label{sec:subtleties}

Our next goal is to restate the key lemma from Sec.~\ref{sec:key-lemma}, 
theorem \texttt{omega-series-closed-form},
using only the reals, as opposed to the complex numbers. We start with the
term $\left|1-\zeta_n^k\right|^2$, which reduces to $2-(\zeta_n^k+\overline{\zeta_n^k})$, 
since $|z|^2 = z\overline{z}$ and $\zeta_n$ is a root of unity. Moreover, $z + \overline{z} = 2\text{Re}(z)$,
where $\text{Re}(z)$ denotes the real part of the complex number $z$. Thus,
$\left|1-\zeta_n^k\right|^2 = 2 - 2\text{Re}(\zeta_n^k)$, which is real.
Moreover, $\zeta_n^k = e^{2\pi i k / n}$, so 
$\text{Re}(\zeta_n^k) = \cos\left(\frac{2\pi k}{n}\right)$, and using the
cosine double angle formula, that reduces to 
$1 - 2\sin^2\left(\frac{\pi k}{n}\right)$. Therefore,
$\left|1-\zeta_n^k\right|^2 = \left|2-2\left(1 - 2\sin^2\left(\frac{\pi k}{n}\right)\right)\right| = \left|4\sin^2\left(\frac{\pi k}{n}\right)\right| = 4\sin^2\left(\frac{\pi k}{n}\right)$.

This suggests defining a sum of sine terms, analogous to \texttt{omega-series}, as follows:
$$\text{\texttt{(sine-series k0 m n)}} \triangleq \sum_{k=k_0}^{m} \frac{1}{\sin^2\left(\frac{2k-1}{2^{n+1}}\pi\right)}.$$
ACL2 proves that these two series are related as
\begin{lstlisting}
(defthmd sine-series-closed-form-lemma
  (implies (and (posp i)
                (posp k)
                (posp n))
            (equal (sine-series i k n)
                   (* 4 (omega-series i k n))))
  :hints ...)
\end{lstlisting}
The main lemma in Sec.~\ref{sec:key-lemma} gives a closed form for the
\texttt{omega-series} term, so we really have
\begin{lstlisting}
(defthmd sine-series-closed-form
  (implies (posp n)
           (equal (sine-series 1 (expt 2 (1- n)) n)
                  (expt 2 (- (* 2 n) 1))))
  :hints ...)
\end{lstlisting}

At this point, care is required to avoid a flaw in the proof, as described
in~\cite{Moorhouse:basel}. Consider 
each sine term in the sum $\frac{1}{\sin^2\left(\frac{2k-1}{2^{n+1}}\pi\right)}$.
Since $n$ is the limit of the Basel sum, we can expect it to be very large, i.e., infinite.
Thus, for a fixed value of $k$, the quotient is nearly zero, so sine acts like the
identity function, and the sine term is nearly equal to
$\frac{1}{\left(\frac{2k-1}{2^{n+1}}\pi\right)^2}
= \frac{2^{2n+2}}{\pi^2}\frac{1}{(2k-1)^2}$. Adding these terms in the series,
we appear to have that
$\sum_{k=k_0}^{m} \frac{1}{\sin^2\left(\frac{2k-1}{2^{n+1}}\pi\right)}
\approx \frac{2^{2n+2}}{\pi^2}\sum_{k=k_0}^{m} \frac{1}{(2k-1)^2}$.
Substituting the closed form for the sine series, this yields
$2^{2n-1} \approx \frac{2^{2n+2}}{\pi^2}\sum_{k=1}^{2^{n-1}} \frac{1}{(2k-1)^2}$,
which simplifies to $\sum_{k=1}^{2^{n-1}} \frac{1}{(2k-1)^2} \approx \frac{\pi^2}{8}$.

Notice that the sum $\sum_{k=1}^{2^{n-1}} \frac{1}{(2k-1)^2}$ is closely
related to the Basel series, containing only the odd terms. As we will see in
Sec.~\ref{sec:putting-together}, this is enough to show the final result.
Unfortunately, the argument above is deeply flawed. The problem is twofold.
First, we are being careless with the notion of ``nearly zero.'' For another, as
$n$ grows, each individual term may be approaching a limit, but the number of
terms in the sum is also growing, so the limit of the sum is not necessarily 
equal to the sum of the limits. It is part of a mathematician's education to
recognize when arguments of this sort are valid and when they are not.

That is also part of the rigor that is built into non-standard analysis, as it
makes the notions such as ``nearly zero'' and ``infinite'' very formal and
precise.
In ACL2(r), this rigor is reflected in
a number of restrictions on the use of these ``non-classical'' notions.
One such restriction is that induction cannot be used to prove arbitrary theorems
about all natural numbers. If the theorem you wish to prove mentions (directly
or indirectly) any of these non-classical notions, then induction can only be
used to prove the theorem for \textbf{standard} natural numbers, which is to
say for the ``finite'' natural numbers. This is a serious restriction, and it
applies in this case because the theorem we are trying to prove is that the 
sum in the left-hand side of the equation is ``almost equal'' to the
term $\frac{\pi^2}{8}$. The restriction is sufficient to keep us from falling 
into the trap laid out by the seductive argument above.

So to complete the proof we must take a different tack. Since we cannot use
induction to reason about a property that uses non-classical notions, we proceed
by proving some lemmas that do not use non-classical notions, and instead result
in some terms that depend on $n$. Once that is done, we can see how the terms
simplify for large values of $n$.

In this particular case, we proceed by using the Taylor series expansion of the
sine function, which was developed in~\cite{Gam:dissertation}. The Taylor series
is an alternating sum, which enables us to find some quick bounds for the
partial sums and the limits: If the first
term in the series is positive (negative), then that first term is an upper 
(lower) bound for the sum.

The first few terms of the Taylor series for $\sin(x)$ are
$$\sin(x) = x - \frac{x^3}{3!} + \frac{x^5}{5!} - \frac{x^7}{7!} + \cdots$$
Using the first two terms of the series, it follows that for $0<x\le2$, 
$\sin(x) \le x$. Similarly, expanding the Taylor series to the first three 
terms, we have that for $0<x\le2$,
$x - \frac{x^3}{6} \le \sin(x)$. These inequalities
can be combined to show that $1 - \frac{x^2}{6}\le\frac{\sin(x)}{x} \le 1$.
After some tedious algebra, ACL2 verifies that for $0<x<\sqrt{3}$,
$\frac{1}{\left(1- \frac{x^2}{6}\right)^2} \le 1 + x^2$. In~\cite{Gam:dissertation},
we showed some strong upper and lower bounds for $\pi$, and using those bounds,
ACL2 proves by computation that $\left(\frac{\pi}{2}\right)^2 < 3$. Combining these results, for
$0<x<\frac{\pi}{2}$, we have that
$$1 \le \left(\frac{x}{\sin(x)}\right)^2 \le 1 + x^2.$$

Next, we apply this result to each term in the sine series, in order to find
upper and lower bounds for the entire series. Consider
$\sum_{k=1}^{2^{n-1}} \frac{1}{\sin^2\left(\frac{2k-1}{2^{n+1}}\pi\right)}$.
First, observe that for $1\le k \le 2^{n-1}$, $\frac{2k-1}{2^{n+1}}\pi < \frac{\pi}{2}$, 
so the lemma above applies. This immediately yields that for $k$ in that range,
$$1 \le \frac{\left(\frac{2k-1}{2^{n+1}}\pi\right)^2}{\sin^2\left(\frac{2k-1}{2^{n+1}}\pi\right)}.$$
Rearranging, this gives an important lower bound for each term:
$$\frac{2^{2n+2}}{\pi^2}{\frac{1}{(2k-1)^2}} \le \frac{1}{\sin^2\left(\frac{2k-1}{2^{n+1}}\pi\right)}.$$
Taking the entire sum and recalling our prior result for the sum on the right, we have that
$$\frac{2^{2n+2}}{\pi^2}\sum_{k=1}^{2^{n-1}} {\frac{1}{(2k-1)^2}} \le \sum_{k=1}^{2^{n-1}} \frac{1}{\sin^2\left(\frac{2k-1}{2^{n+1}}\pi\right)} = 2^{2n-1}.$$
Rearranging terms once more, this shows that
$$\sum_{k=1}^{2^{n-1}} {\frac{1}{(2k-1)^2}} \le \frac{\pi^2}{2^{2n+2}}\cdot 2^{2n-1} = \frac{\pi^2}{8}.$$
As previously mentioned, the sum on the left is closely related to the Basel series, 
containing only the odd terms. In ACL2, we define this as
\begin{lstlisting}
(defun basel-odds (i n)
  (declare (xargs :measure (nfix (- n i))))
  (if (zp (- n i))
      0
      (+ (expt (- (* 2 i) 1) -2)
         (basel-odds (1+ i) n))))
\end{lstlisting}
Then the lower bound is given by
\begin{lstlisting}
(defthmd big-lower-bound-lemma-specialized-3
  (implies (posp n)
           (<= (basel-odds 1 (1+ (expt 2 (1- n))))
               (/ (expt (acl2-pi) 2) 8)))
  :hints ...)
\end{lstlisting}

Now we turn our attention to the upper bound. We start with
$$\frac{\left(\frac{2k-1}{2^{n+1}}\pi\right)^2}{\sin^2\left(\frac{2k-1}{2^{n+1}}\pi\right)} 
\le 1 + \left(\frac{2k-1}{2^{n+1}}\pi\right)^2.$$
Dividing by the numerator of the left-hand side of the inequality, we have that
$$\frac{1}{\sin^2\left(\frac{2k-1}{2^{n+1}}\pi\right)} 
\le \frac{2^{2n+2}}{\pi^2}{\frac{1}{(2k-1)^2}} + 1.$$
As before, taking sums yields
$$2^{2n-1} = \sum_{k=1}^{2^{n-1}} \frac{1}{\sin^2\left(\frac{2k-1}{2^{n+1}}\pi\right)}
\le \frac{2^{2n+2}}{\pi^2}\sum_{k=1}^{2^{n-1}}{\frac{1}{(2k-1)^2}} + 2^{n-1}.$$
Again, we rearrange terms to get
$$\sum_{k=1}^{2^{n-1}}{\frac{1}{(2k-1)^2}} \ge 
\frac{\pi^2}{8} - \frac{\pi^2}{2^{n+3}}.$$

Combining these two bounds,
we have that, for any large integer $n$,
$$\frac{\pi^2}{8}  - \frac{\pi^2}{2^{n+3}}
\le \sum_{k=1}^{2^{n-1}}{\frac{1}{(2k-1)^2}}
\le \frac{\pi^2}{8}.$$
Taking standard parts on all sides, we conclude that
$$\frac{\pi^2}{8}  - {\vphantom{\frac{\pi^2}{2^{n+3}}}}^*\left(\frac{\pi^2}{2^{n+3}}\right)
\le {\vphantom{\sum_{k=1}^{2^{n-1}}{\frac{1}{(2k-1)^2}}}}^*\left(\sum_{k=1}^{2^{n-1}}{\frac{1}{(2k-1)^2}}\right)
\le \frac{\pi^2}{8}.$$
As $n$ grows large, the term $\frac{\pi^2}{2^{n+3}}$ becomes smaller and smaller.
In the rigorous language of non-standard analysis, we say that for large $n$, 
the term $\frac{\pi^2}{2^{n+3}}$ is infinitesimal, so its standard part is zero.
Thus, we have that for any large $n$,
$$\frac{\pi^2}{8} 
\le {\vphantom{\sum_{k=1}^{2^{n-1}}{\frac{1}{(2k-1)^2}}}}^*\left(\sum_{k=1}^{2^{n-1}}{\frac{1}{(2k-1)^2}}\right)
\le \frac{\pi^2}{8},$$
hence
$${\vphantom{\sum_{k=1}^{2^{n-1}}{\frac{1}{(2k-1)^2}}}}^*\left(\sum_{k=1}^{2^{n-1}}{\frac{1}{(2k-1)^2}}\right)
= \frac{\pi^2}{8}.$$
That is to say, the infinite sum converges to $\frac{\pi^2}{8}$, which is exactly what we wanted to show.
In ACL2, we can express this as
\begin{lstlisting}
(defthmd basel-odds-closed-form
  (implies (and (posp n)
                (i-large n))
           (equal (standard-part (basel-odds 1 (1+ (expt 2 (1- n)))))
                  (/ (expt (acl2-pi) 2) 8)))
  :hints ...)
\end{lstlisting}
There is still a small issue in that the upper limit of the sum is $2^{n-1}$.
Technically, we haven't proved the sum $\sum_{k=1}^{N} \frac{1}{(2k-1)^2}$ converges for all values of $N$,
only when $N$ is a power of 2. But as we'll see in the next section, this is 
all that is required to prove the convergence of the Basel series.

\section{Putting It All Together}
\label{sec:putting-together}

In the previous section, we found that the sum of the odd terms in the Basel series
converges to $\frac{\pi^2}{8}$. In this section, we extend that result to the
entire series by following another idea of Euler's that splits the series into
its odd- and even-indexed terms.
\begin{align*}
\sum_{k=1}^{\infty} \frac{1}{k^2} 
&= \sum_{k=1}^{\infty} \frac{1}{(2k-1)^2} + \sum_{k=1}^{\infty} \frac{1}{(2k)^2} \\
&= \sum_{k=1}^{\infty} \frac{1}{(2k-1)^2} + \frac{1}{4}\sum_{k=1}^{\infty} \frac{1}{k^2} \\
\end{align*}
It follows that
$$\sum_{k=1}^{\infty} \frac{1}{k^2} = \frac{4}{3} \sum_{k=1}^{\infty} \frac{1}{(2k-1)^2} = \frac{4}{3} \cdot \frac{\pi^2}{8} = \frac{\pi^2}{6}.$$

This argument can be carried out in ACL2 as follows. First, we show how a partial
sum of the odd and even terms can be combined into a partial sum of the entire 
series:
\begin{lstlisting}
(defthmd basel-series-split-evens-odds
  (implies (and (natp i)
                (natp n))
           (equal (+ (basel-odds i n)
                     (basel-evens i n))
                  (basel-series (1- (* 2 i)) (1- (* 2 n)))))
  :hints ...)
\end{lstlisting}
A trivial induction shows that the sum of the even terms is just a quarter of 
the sum of the entire series. Unfortunately, the upper bounds of the series
are not the same, so we have to take some care. Fixing the lower bound of the
series as $i=1$, what we have is
\begin{lstlisting}
(defthmd basel-series-split-just-odds-complete
  (implies (natp n)
           (equal (+ (basel-odds 1 n)
                     (* 1/4 (basel-series 1 n)))
                  (basel-series 1 (1- (* 2 n)))))
  :hints ...)
\end{lstlisting}
Next, we take the standard part of both sides. As we mentioned previously,
taking the standard part of a sum is the same as adding the standard parts of 
the summands, but things are not as simple for products. The standard part of
the products is the product of the standard parts only if both factors are 
limited. Recall from Sec.~\ref{sec:series} that the Basel series is always
between 0 and 2, so it is in fact limited. Thus, we can conclude that
\begin{lstlisting}
(defthmd standard-part-basel-series-split-just-odds-complete-2
  (implies (posp n)
           (equal (+ (standard-part (basel-odds 1 (1+ (expt 2 (1- n)))))
                     (* 1/4 (standard-part 
                             (basel-series 1 (1+ (expt 2 (1- n)))))))
                  (standard-part 
                   (basel-series 1 (1- (* 2 (1+ (expt 2 (1- n)))))))))
  :hints ...)
\end{lstlisting}
Again, note that the two summations have different upper bounds. But this
time we are taking the standard part of the sums, and as we saw in
Sec.~\ref{sec:subtleties}, the standard parts are equal. This allows us
to make the upper bounds equal and combine terms, resulting in
\begin{lstlisting}
(defthmd standard-part-basel-series-split-just-odds-complete-4
  (implies (and (posp n) 
                (i-large n))
          (equal (standard-part (basel-series 1 (1+ (expt 2 (1- n)))))
                 (* 4/3 
                    (standard-part 
                     (basel-odds 1 (1+ (expt 2 (1- n))))))))
  :hints ...)
\end{lstlisting}
At this point, we can use the result from the previous section, and we can
conclude that the Basel series converges to $\frac{\pi^2}{6}$, as desired.
This is almost the complete proof, but it still only resolves the issue when the
upper bound is a power of 2. But again we observe that the standard part of
partial sums is the same, so we actually have the more general result:
\begin{lstlisting}
(defthmd basel-series-closed-form
  (implies (and (posp n)
                (i-large n))
           (equal (standard-part (basel-series 1 n))
                  (/ (expt (acl2-pi) 2) 6)))
  :hints ...)
\end{lstlisting}
That completes the proof of the Basel problem in ACL2(r), although we prefer
to state it slightly differently. Rather than rely on the notion of standard
part, we prefer to use the notion of ``infinitely close,'' which leaves the
Basel series in its original form, and is closer in spirit to the idea of limits. 
Thus, we restate the final theorem as follows:
\begin{lstlisting}
(defthmd basel-series-closed-form-close
  (implies (and (posp n)
                (i-large n))
           (i-close (basel-series 1 n)
                    (/ (expt (acl2-pi) 2) 6)))
  :hints ...)
\end{lstlisting}

\section{Conclusion}
\label{sec:conclusion} 

In this paper, we presented a formalization of the Basel problem in ACL2(r).
Euler's original proof worked by factoring the sine function into an infinite 
product, and formalizing this idea directly would have presented some formidable
challenges in ACL2(r). For one thing, ACL2 does not have infinite sets, so any
discussion of an infinite product is problematic. For another, the justification
of the factorization itself requires the Weierstrass factorization theorem from
complex analysis, which is a deep result not yet formalized in ACL2(r). So we
followed a different path, which is an algebraic treatment of a geometric proof
of the Basel problem.

A key part of the proof is that the sum of the even terms in the Basel series 
is exactly a quarter of the sum of the entire series. This idea can be 
generalized to show that the sum of the Basel series can also be expressed
as a product over the primes, showing the deep connections between what we now
call the Riemann zeta function and prime numbers. The Euler product formula states that
$$\zeta(2) = \sum_{i=1}^{\infty} \frac{1}{i^2} = \prod_{p\text{ prime}} \frac{1}{1-\frac{1}{p^2}}.$$
The proof of this result combines the argument done in Sec.~\ref{sec:putting-together}
with Eratosthenes' sieve. We plan to formalize this result in ACL2(r).

\nocite{*}
\bibliographystyle{eptcs}
\bibliography{basel}
\end{document}